\pdfoutput=1
\documentclass[letterpaper]{article}
\usepackage{arxiv}
\usepackage[T1]{fontenc}
\usepackage{lmodern}
\usepackage[hyphens]{url}
\usepackage{graphicx}
\usepackage{natbib}
\usepackage{caption}
\usepackage{algorithm}
\usepackage{algorithmic}
\usepackage{booktabs}
\usepackage[section]{placeins}

\renewenvironment{abstract}{\centerline{\large\bfseries Abstract}\begin{quote}}{\end{quote}}
\title{Hardware Hallucinations: When Code Agents Fabricate Hardware Facts}
\author{Yongjie Qian, Ke Gao, Yize Wu, Ling Li\\
Institute of Software, Chinese Academy of Sciences, Beijing, China\\
Emails: qianyongjie25@mails.ucas.ac.cn, gaoke@iscas.ac.cn, wuyize2021@iscas.ac.cn, liling@iscas.ac.cn\\
Corresponding authors: Ke Gao and Ling Li}

\begin{document}
\maketitle

\begin{abstract}
Code agents are increasingly used to generate architecture-specific code such as GPU kernels and SIMD implementations. However, their effectiveness is fundamentally limited by the insufficient hardware knowledge encoded in foundation models. In these scenarios, foundation models frequently fabricate hardware properties when making hardware claims, while existing compiler- or unit-test-based approaches may fail to detect such errors, as incorrect hardware claims may neither violate compilation rules nor trigger observable failures under testing. Consequently, these incorrect claims are often discovered only after subsequent code generation has already been built upon them, leading to costly but unnecessary token consumption during self-evolving repair.

In this work, we observe that, unlike software bugs that require iterative refinement, hardware-related errors can be efficiently addressed through timely input of verified hardware knowledge into the claims. However, retrieval-augmented generation (RAG) is often triggered reactively after failures occur, and its queries can be guided by hallucinated assumptions, resulting in both untimely and inefficient knowledge input. To address this issue, we first propose Hardware Hallucination, a systematic categorization of hardware-related agentic hallucinations, enabling efficient identification and retrieval of relevant hardware facts. Based on this, we then propose Selective Fact Grounding (SFG), which monitors the agent workflow, selects high-risk hardware claims by measured risk, and injects verified hardware knowledge when it detects a conflict, reducing the erroneous claims that propagate into subsequent code and thereby reducing token consumption. Evaluations on Claude Code with multiple state-of-the-art foundation models demonstrate that SFG achieves up to 76.3\% reduction of token consumption relative to test-and-fix, at comparable pass rates and with no significant speedup difference on jointly passed tasks.
\end{abstract}

\section{Introduction}

Code agents are increasingly used to generate architecture-specific code, such as GPU kernels and SIMD programs. For these tasks, hardware knowledge must be explicitly injected into function claims and the corresponding generated code, including shared memory capacity, vector widths, and supported intrinsics. The accuracy of such hardware information is critical to successful compilation, functional correctness, or achieving expected performance improvements \cite{li2026cudahercules,ouyang2025kernelbench,han2025vecintrinbench}. 

This poses a significant challenge, as hardware knowledge is fragmented, distributed across extensive technical manuals, and tightly coupled with specific devices and tool chains. Consequently, agents are prone to hallucinate or fabricate incorrect hardware facts during the generation of hardware-dependent claims, and subsequently treat these erroneous claims as premises for further code generation.

Existing code hallucination detection methods~\cite{tian2024codehalu,krishna2025importing} and agent frameworks typically rely on compiler- and unit-test-based feedback to detect errors during code generation. This approach is effective for software bugs that produce explicit failure signals, yet it falls short for incorrect hardware claims. Such claims can escape both compilation checks and basic tests, allowing them to persist undetected through standard validation pipelines.

\begin{figure}[!htb]
\centering
\includegraphics[width=.60\linewidth]{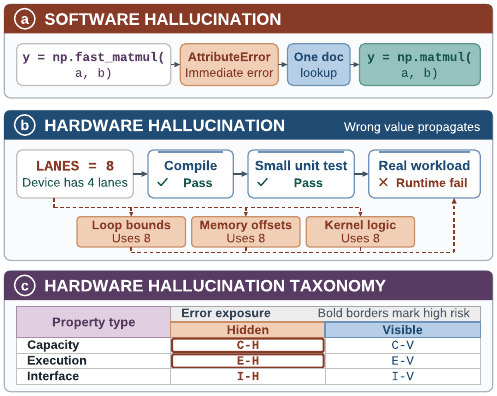}
\caption{Software and hardware hallucinations. A fabricated software call can fail immediately. A wrong hardware value can pass compilation and a small unit test before a real workload exposes the error. The taxonomy groups hardware claims by property type into Capacity, Execution, and Interface, and by error exposure into Hidden and Visible. Bold borders mark the high-risk Hidden Capacity and Hidden Execution categories.}
\label{fig:hallucination_comparison}
\end{figure}

Retrieval-augmented generation offers an alternative by grounding generation in external documentation~\cite{lewis2020retrieval}, yet static retrieval struggles with hardware-specific code. Queries formed on hallucinated assumptions retrieve irrelevant passages, and static document retrieval cannot capture device-dependent or toolchain-specific facts that require dynamic validation. In practice, both test-and-fix and static RAG fail to uncover these errors early. Figure~\ref{fig:hallucination_comparison} illustrates how a device-dependent claim can successfully pass compilation and standard tests while remaining incorrect on the target hardware.

These hallucinations can have substantial downstream effects when later code relies on them until a conflicting workload exposes the error. Repair is then costly and inefficient because iterative refinement repeatedly traces the error to its original claim, inspects dependent decisions, and regenerates affected code.

We introduce Hardware Hallucination, a systematic definition and taxonomy of hardware-related errors. We then propose Selective Fact Grounding (SFG), which uses hardware hallucination detection and targeted knowledge input to reduce token use during hardware-related code generation and repair. Its central insight is that verified hardware knowledge can efficiently address these errors when supplied as claims arise, with suitable knowledge organization and framework intervention.

\textbf{Hardware Hallucination}. We collect and categorize hardware claims into a 3$\times$2 taxonomy matrix, to enable efficient identification and retrieval of relevant hardware facts. The 3 rows classify claims by property type into \textbf{Capacity}, \textbf{Execution} and \textbf{Interface}, while the 2 columns characterize each claim as \textbf{Hidden} or \textbf{Visible} based on its error exposure.

\textbf{Selective Fact Grounding (SFG)}. SFG targets hardware hallucination mitigation through timely knowledge input. Specifically, it monitors the agent workflow and pauses generation after a tool call returns whenever a claim of a high-risk property is detected. These claims are then verified against official specifications first, falling back to compiler diagnostics and on-device unit testing when specification lookup alone remains inconclusive. Once the retrieved ground truth contradicts a selected claim, SFG identifies it as a hallucination, patches it with the verified fact, and injects the corrected claim back into the agent trajectory so that subsequent reasoning proceeds on a sound premise.

Our evaluation examines the two empirical decisions underlying SFG. Measurements on KernelBench and QiMeng-LibBench test whether the taxonomy identifies high-risk Hidden properties. Experiments with Claude Code and multiple state-of-the-art base models then test whether early grounding reduces repair cost. SFG uses up to 76.3\% fewer tokens than Test-and-fix at comparable pass rates.

Our contributions are threefold:
\begin{itemize}
\item Systematic characterization and taxonomy of hardware hallucinations. To the best of our knowledge, we present the first systematic statistical analysis and formal definition of hardware hallucinations in architecture-specific code generation. We develop a multidimensional taxonomy integrating core hardware properties with compiler detectability, providing an actionable map of their sources, manifestations, detectability, and impacts on code-generation decisions. 
\item Risk-guided Selective Fact Grounding (SFG). Building on our taxonomy, we propose SFG to proactively monitor hardware claims that affect code-generation decisions, select them by measured risk, and inject precisely matched verified facts only when necessary. Unlike static RAG, SFG does not rely on an agent to initiate retrieval from potentially erroneous assumptions, enabling fine-grained, on-demand mitigation before hallucinations propagate.
\item Extensive empirical evaluation. Evaluations using Claude Code with multiple frontier foundation models demonstrate that SFG maintains comparable pass rates while reducing token consumption by up to 76.3\%. Round-cap, timing, and property-selection controls locate where the gains come from. Furthermore, our taxonomy establishes a foundation for future hallucination-specific fine-tuning and reinforcement learning.
\end{itemize}

\section{Background \& Related Work}
\label{sec:related}
\textbf{Code hallucination.}
Prior work partitions code hallucinations into Mapping, Naming, Resource, and Logical types~\cite{tian2024codehalu}, with fabricated APIs and supply-chain vulnerabilities as visible symptoms~\cite{krishna2025importing}. Surveys and benchmarks confirm their persistence~\cite{ji2023survey,rawte2023survey,huang2023survey,chen2021evaluating,austin2021mbpp,li2022alphacode,roziere2023codellama}, while cross-file benchmarks expose runtime failures from platform APIs, dependencies, and project-level context~\cite{cassano2023multiple,ding2024crosscodeeval,yang2024deprepair,jimenez2024swebench,jiang2024sweagent}. Recent studies examine real-world developer edits of AI-generated code~\cite{liang2026learning} and repository-level code reasoning~\cite{wang2026reporeasoner}. Scaling training data has suppressed many Mapping and Naming errors, yet Resource hallucinations persist because they depend on private contexts and environment-specific configurations. Existing taxonomies remain device-agnostic, leaving hardware resource constraints unaddressed.

\textbf{Hardware code generation.}
KernelBench and CUDAHercules evaluate LLM-generated GPU kernels and expose persistent hardware defects including inaccurate resource estimation, illegal memory accesses, and misconfigured tuning parameters~\cite{ouyang2025kernelbench,li2026cudahercules}. Recent work extends RL-based finetuning and harness engineering to CUDA kernel generation~\cite{mahmud2026multiturn,shui2026harness}. CUDA-L1 trains a model to optimize CUDA kernels with contrastive reinforcement learning~\cite{li2026cudal1}. VecIntrinBench and IntrinTrans target cross-ISA vector intrinsic translation with widespread extension incompatibilities, lane semantic misuse, and logic failures~\cite{han2025vecintrinbench,han2025intrintrans}, while AutoVecCoder teaches LLMs to generate explicitly vectorized code~\cite{li2026autoveccoder}. ContractHIL-HLS introduces hardware-in-the-loop feedback for HLS design~\cite{zhang2026contracthil}, and CHIA provides an agentic framework for hardware/software co-design~\cite{cui2026chia}. Together they establish that hardware-specific knowledge directly governs generation quality, yet binary pass-or-fail outcomes at the task level can neither identify subtle claims that silently avoid compilers nor quantify the cascading impact of such latent errors.

\textbf{Retrieval-augmented generation.}
RAG supplies external documents during generation~\cite{lewis2020retrieval,gao2023retrieval}. It supports code generation, in-context learning, and adaptive or active retrieval~\cite{parvez2023redcoder,zhou2023docprompting,ram2023incontext,shi2023replug,jiang2023flare}. Self-RAG learns when to retrieve, and Repoformer selects when to retrieve repository context for code completion~\cite{asai2023selfrag,wu2024repoformer}. Other work studies retrieval quality, uncertainty, and tool-guided repair~\cite{yu2024chainofnote,sah2026beyond,sriram2026tool}. SFG adds a risk-based selection step during generation between claim extraction and verification. It checks selected hardware claims and injects verified facts when those claims conflict with the evidence. Our retrieval baseline is Static RAG, which supplies fixed manual passages.

\textbf{Agent repair.}
Code agents mitigate hallucinations through test-and-fix loops, self-reflective debugging, and tool invocation~\cite{chen2024selfdebug,olausson2023repair,shinn2023reflexion,madaan2023selfrefine,yao2023react,schick2023toolformer}. Subsequent efforts introduce structured feedback with robust stopping criteria~\cite{ray2026structured,wu2026verify}, rethink repair strategy exploration~\cite{jiang2026phoenix}, provide typed revision contracts~\cite{gao2026looping}, leverage code property graphs for multi-perspective repair~\cite{huang2026multi}, and employ profiler-guided refinement for repository-level optimization~\cite{deng2026perfagent}. Mixture-of-prompts optimization and evidence-guided compiler tuning further expand this landscape~\cite{peng2026multilevel,li2026autopass}. However, these approaches rely on runtime feedback from compilers or tests to trigger iterative repair. Deferring all correction to final execution fails to intercept errors early, allowing defects to accumulate across the pipeline and escalating subsequent repair costs.

\section{Hardware Hallucinations}
\label{sec:hardware_claims}

\begin{figure}[!htb]
\centering
\includegraphics[width=\linewidth]{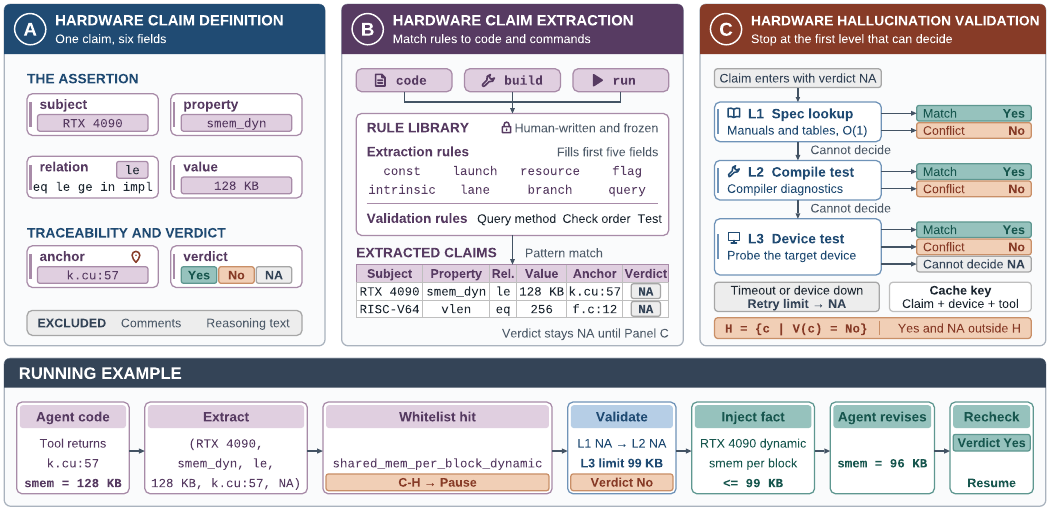}
\caption{Hardware hallucination detection pipeline. Panel A defines a hardware claim with six fields and excludes comments and reasoning text. Panel B applies a frozen rule library written by humans to code, build commands, and run commands. Extraction rules fill the first five fields. Validation rules provide the query method, check order, and test used to assign the verdict. Panel C starts with a specification lookup and proceeds to a compile test and a device test as needed, stopping at the first level that can decide. Claims with verdict No form the hardware hallucination set. The running example traces an RTX 4090 shared memory claim through extraction, a whitelist-triggered pause, validation, fact injection, code revision, and a successful recheck that lets the agent resume.}
\label{fig:pipeline_overview}
\end{figure}

Figure~\ref{fig:pipeline_overview} illustrates the hardware hallucination detection workflow. It formalizes hardware claims, extracts structured claims from agent-generated code, and applies lightweight deterministic tests to verify them. The following subsections describe the claim definition, extraction, and validation stages in turn.

\FloatBarrier
\subsection{Hardware Claim Definition}

To enable automated detection, we formalize every hardcoded hardware assertion as the six-tuple in Equation~\ref{eq:hardware-claim}.

\begin{equation}
\label{eq:hardware-claim}
\begin{array}{c}
\mathrm{Claim} = (\mathrm{subject}, \mathrm{property}, \mathrm{relation},\\
\mathrm{value}, \mathrm{anchor}, \mathrm{verdict})
\end{array}
\end{equation}

The first four fields jointly define the assertion. Subject and property identify which hardware fact is claimed, value captures the concrete number or symbol embedded in code, and relation specifies how the value constrains that fact. Five relation types suffice: \texttt{eq} for exact match, \texttt{le} and \texttt{ge} for bounds, \texttt{in} for set membership, and \texttt{impl} for capability implication. Together they span the assertion patterns arising in hardware code while keeping every claim both machine-parsable and verifiable.

Anchor links the claim to its source location in \texttt{file:line} format. Verdict is initialized to \texttt{NA} and updated through validation, flipping to \texttt{Yes} when evidence confirms the asserted relation and to \texttt{No} when evidence contradicts it. It stays \texttt{NA} only when no validation level can reach a decision. 

A statement qualifies as a hardware claim only when it appears within code, a build command, or a run command, and materially affects compilation or execution. Comments and reasoning text are excluded. The property field is open-ended. Each claim takes its property's fixed exposure label from the rules set before evaluation (Appendix Table~\ref{tab:app_schema}). Compilation, linking, or execution is expected to strongly reject an incorrect Visible value. Ordinary feedback is expected to miss the source of an incorrect Hidden value. Equation~\ref{eq:metric-property-risk} uses measured miss rates and replay weights independently of these labels. All four selected properties are Hidden (Appendix Table~\ref{tab:app_property_risk}). Table~\ref{tab:hardware_hallucination} shows that Hidden cells miss 72--91\% of refuted claims and Visible cells miss 8--20\%.

\begin{table}[!htb]
\centering
\small
\begin{tabular*}{\linewidth}{@{\extracolsep{\fill}}lrrrr}
\toprule
Cell & Ref. & MR & Damage & L1+L2\\
\midrule
C-H & 78 & 66/78 & .404 & 4.8\%\\
C-V & 50 & 8/50 & .027 & 88.9\%\\
E-H & 75 & 68/75 & .441 & 6.7\%\\
E-V & 61 & 12/61 & .036 & 35.7\%\\
I-H & 47 & 34/47 & .051 & 14.5\%\\
I-V & 66 & 5/66 & .013 & 69.4\%\\
\bottomrule
\end{tabular*}
\caption{Hardware Hallucination taxonomy across both benchmarks. Cell encodes property type (C=Capacity, E=Execution, I=Interface) and exposure (H=Hidden, V=Visible). Ref. is the number of refuted claims. MR is the miss rate, i.e., how many refuted claims pass compilation and basic tests undetected. Damage is the risk score from Eq.~\ref{eq:metric-property-risk}. L1+L2 is the fraction of claims resolvable by specification lookup and compile testing alone.}
\label{tab:hardware_hallucination}
\end{table}

\FloatBarrier
\subsection{Hardware Claim Extraction}

The extraction pipeline scans code, build commands, and run commands in batch, emitting structured claims accordingly. A frozen, human-authored rule library matches hardware assertions across these inputs and populates the corresponding claim fields.

The library encodes eight patterns. \texttt{const} targets hardware constants, \texttt{launch} targets launch configurations, \texttt{resource} targets resource declarations, and \texttt{flag} targets architecture flags. \texttt{intrinsic} captures intrinsic calls, \texttt{lane} captures SIMD lane assumptions, \texttt{branch} captures device-dependent branches, and \texttt{query} captures device queries. Each match populates the first five fields and produces a single claim with verdict \texttt{NA}. Because GPU kernels and SIMD code express such assertions through regular syntax, property-specific rules reliably avoid matching unrelated constants. Extraction precision and recall are reported in Appendix Table~\ref{tab:app_extraction}.

Panel~B of Figure~\ref{fig:pipeline_overview} separates two rule types. Extraction rules define match conditions and populate the subject, property, relation, value, and anchor fields. Validation rules associate each property with a query method, a check order, and a decision test. Both rule types are authored on the discovery split and frozen prior to evaluation, so the evaluation split receives no additional patterns. Every extracted claim therefore leaves Panel~B carrying verdict \texttt{NA}. Panel~C then follows the frozen check order, terminating once one level assigns \texttt{Yes} or \texttt{No}, or continuing until all three levels fail to reach a decision.

\subsection{Hardware Hallucination Validation}

Validation adopts a three-level hierarchy, illustrated in Panel~C of Figure~\ref{fig:pipeline_overview}, where each level corresponds to a progressively more expensive verification mechanism. Specification lookup, compile testing, and device testing are applied in sequence, and the pipeline halts at the earliest level that resolves a given claim.

Every claim initially carries verdict \texttt{NA}. At L1, the system performs an $O(1)$ lookup against indexed official manuals and static tables. If the claim remains undecided, L2 constructs a minimal program and extracts diagnostics from the compiler, assembler, or linker. Should ambiguity persist, L3 executes a minimal program on the target device or reads hardware registers directly. Evidence consistent with the asserted relation yields \texttt{Yes}, while contradictory evidence yields \texttt{No}. Only L3 is permitted to leave the final verdict as \texttt{NA}. All property mappings and test templates are frozen on the discovery split.

A timeout or unavailable device never triggers \texttt{No}. The system retries up to a fixed limit and retains \texttt{NA} when all attempts are exhausted. Each result is cached by claim, device, and tool configuration, so identical subsequent queries reuse the prior verdict without redundant computation.

Let $V(c)$ denote the verdict assigned to claim $c$. Equation~\ref{eq:hallucination-set} defines the hardware hallucination set.

\begin{equation}
\label{eq:hallucination-set}
H = \{ c \mid V(c) = \texttt{No} \}
\end{equation}

Claims receiving \texttt{Yes} or \texttt{NA} are excluded from $H$, since \texttt{Yes} indicates agreement with verified facts and \texttt{NA} reflects insufficient evidence rather than confirmed error.

For run $i$ with test suite $\mathcal{T}_i$ and final code $C_i$, Equation~\ref{eq:pass-rate} gives the fraction of runs that pass every test.
\begin{equation}
\label{eq:pass-rate}
\mathrm{pass\;rate}=\frac{1}{N}\sum_{i=1}^{N}\mathbf{1}\!\left[\forall t\in\mathcal{T}_i,\,t(C_i)=\mathrm{pass}\right].
\end{equation}
Let $B(c)$ record whether claim $c$ passes compilation and basic tests. Equation~\ref{eq:miss-rate} gives the fraction of refuted claims that pass these checks.
\begin{equation}
\label{eq:miss-rate}
\mathrm{MR}=\frac{\sum_{c\in H}\mathbf{1}[B(c)=\mathrm{pass}]}{|H|}.
\end{equation}

\section{Selective Fact Grounding}
\label{sec:sfg}

SFG checks selected hardware claims while the agent generates code. After each tool call returns, it extracts claims and pauses generation whenever a whitelisted claim needs validation. It checks specifications first, then compile probes and device probes until one resolves the claim. If a claim is refuted, SFG injects the verified fact so the agent can revise dependent code in place. SFG rechecks each revision. KernelBench passes fall from 172 to 143 without this recheck (Appendix Table~\ref{tab:app_ablation}). The bottom of Figure~\ref{fig:pipeline_overview} follows one claim through these steps.

For a property $p\in\mathcal{P}$, we compute its risk on discovery runs.
\begin{equation}
\label{eq:metric-property-risk}
r(p)=\Pr(\mathrm{silent\_fail}\mid V(c)=\texttt{No},\,p)\,w(p).
\end{equation}
A silent failure occurs when a refuted claim passes compilation and basic tests, as in Equation~\ref{eq:miss-rate}. The weight $w(p)$ is the pass-rate loss estimated by replacing one claim at a time and replaying failed discovery runs. The whitelist is $W=\{p\in\mathcal{P}\mid r(p)\geq\tau\}$. We choose $\tau$ to maximize discovery utility $U(\tau)=\mathrm{pass}(\tau)-0.25\,\mathrm{token}(\tau)$. Pass is in percentage points and token cost is in thousands per task. We also tune the round cap $k$ on discovery data and freeze both settings for evaluation (Appendix Tables~\ref{tab:app_threshold}--\ref{tab:app_rounds}).

Algorithm~\ref{alg:sfg} resumes generation after each check and stops at the round cap or when no whitelisted claim remains pending. Let $n$ be the number of selected claims per round, $h$ the cache hit rate, $c_p$ the average probe cost per cache miss, and $c_t$ the cost of one revision in the same units. Using $k$ rounds and assuming one revision per round, the expected overhead is $\mathrm{Cost}_{\mathrm{SFG}}\approx k[n(1-h)c_p+c_t]$.

\begin{algorithm}[H]
\caption{Selective Fact Grounding}
\label{alg:sfg}
\textbf{Input:} Agent trajectory $T$, extractor $E$, whitelist $W$, cache $F$, max rounds $k$\\
\textbf{Output:} Grounded code $C^*$
\begin{algorithmic}[1]
\STATE $\mathrm{context}\leftarrow T$
\FOR{$\mathrm{round}=1$ \TO $k$}
    \STATE $\mathrm{stream}\leftarrow\mathrm{Agent.Generate}(\mathrm{context})$
    \WHILE{$e\leftarrow\mathrm{stream.NextToolReturn}()$}
        \STATE $Q\leftarrow E.\mathrm{Observe}(e)$
        \STATE $\mathcal{U}\leftarrow\{q\in Q\mid q.\mathrm{prop}\in W\land V(q)=\texttt{NA}\}$
        \IF{$\mathcal{U}\neq\emptyset$}
            \STATE $\mathrm{stream.pause}()$
            \FORALL{$q\in\mathcal{U}$}
                \IF{$\mathrm{CacheKey}(q)\in F$}
                    \STATE $(\mathrm{verdict},\mathrm{fact})\leftarrow F[\mathrm{CacheKey}(q)]$
                \ELSE
                    \STATE $(\mathrm{verdict},\mathrm{fact})\leftarrow\mathrm{Adjudicate}(q)$
                    \STATE $F[\mathrm{CacheKey}(q)]\leftarrow(\mathrm{verdict},\mathrm{fact})$
                \ENDIF
            \ENDFOR
            \STATE $R\leftarrow\{(q,\mathrm{fact})\mid q\in\mathcal{U}\land\mathrm{verdict}(q)=\texttt{No}\}$
            \STATE $\mathrm{context}\leftarrow\mathrm{Inject}(\mathrm{context},R)$
            \STATE $\mathrm{stream.resume}(\mathrm{context})$
        \ENDIF
    \ENDWHILE
    \IF{$E.\mathrm{Pending}(W)=\emptyset$}
        \STATE \textbf{break}
    \ENDIF
\ENDFOR
\RETURN $\mathrm{stream.code}()$
\end{algorithmic}
\end{algorithm}

\section{Evaluation}
\label{sec:setup}
\subsection{Experiment Setup}

\textbf{Benchmarks.}
KernelBench~\cite{ouyang2025kernelbench} comprises 250 GPU kernel optimization tasks at Levels 1--3, split into 150 discovery and 100 evaluation tasks. Its workloads stress CUDA generation under GPU memory, thread organization, and vectorization constraints, thereby exposing incorrect hardware constants and execution assumptions. QiMeng-LibBench~\cite{qmlibbench2026} comprises 85 cross-ISA SIMD migration tasks, split into 51 discovery and 34 evaluation tasks, covering vector-width assumptions, intrinsics, and firmware support across major CPU instruction-set architectures. All claim rules, validation probes, risk scores, the property whitelist, and stopping criteria are calibrated solely on the discovery splits and frozen throughout evaluation. Property claim-rate rankings agree across the two splits, with Spearman correlations of 0.943 on KernelBench and 0.886 on QiMeng-LibBench (Appendix Table~\ref{tab:app_stability}).

\textbf{Models and Hardware.}
We evaluate GPT-5.6-sol, DeepSeek-V4-Pro, and MiniMax-M3 through a common Claude Code agent scaffold. All models use temperature $T{=}0$, top-$p{=}0.95$, an 8K-token output limit, no sampling perturbation, and one generation per task. KernelBench runs on an NVIDIA RTX 4090 with the CUDA 12.8 \texttt{nvcc} toolchain. QiMeng-LibBench spans x86-64, ARM64, LoongArch64, and RISC-V64 platforms, with compilers, runtimes, and target identifiers listed in Appendix Table~\ref{tab:app_tools}.

\textbf{Baselines.}
Vanilla generates code without external hardware facts. Static retrieval-augmented generation (Static RAG, abbreviated RAG in tables) injects three frozen passages from official manuals once before generation. Test-and-fix (T\&F) uses only compiler diagnostics and test results as feedback. Static RAG, T\&F, and SFG share the claim extractor, result cache, and test harness. SFG alone uses L1--L3 validation in the generation loop.

\textbf{Method Configurations.}
All methods start from the same prompt and agent scaffold. Table~\ref{tab:sfg_vs_tf} lists the capabilities and stop rules. The SFG whitelist contains four properties chosen on the discovery splits. Appendix~\ref{app:benchmarks} gives the agent settings and probe retry rules.

\begin{table}[!htb]
\centering
\small
\begin{tabular*}{\linewidth}{@{\extracolsep{\fill}}lll@{}}
\toprule
Setting & SFG & T\&F\\
\midrule
Claim extractor & Shared & Shared\\
Test harness & Shared & Shared\\
L1--L3 validation & Yes & No\\
Intervention & After each tool return & After a failed test\\
             &                        & or compilation\\
Stop condition & Two rounds or no & Test pass or\\
               & pending claim   & five rounds\\
\bottomrule
\end{tabular*}
\caption{SFG vs.\ T\&F. The round caps govern different operations, and each method uses its own tool-call budget.}
\label{tab:sfg_vs_tf}
\end{table}

\textbf{Metrics.}
We use task pass rate and claim miss rate from Equations~\ref{eq:pass-rate} and \ref{eq:miss-rate}. We report Wilson confidence intervals for proportions, stratify by model, cluster by task, use 2{,}000 bootstrap resamples for paired comparisons, and apply Holm correction within each family of planned tests. A human audit confirms 190 of 200 KernelBench verdicts and 193 of 200 QiMeng-LibBench verdicts (Appendix Table~\ref{tab:app_instrument}). Appendix Table~\ref{tab:app_planned} lists all planned comparisons. Three fixed-seed subset reruns change pass rates by at most 2.2 percentage points in standard deviation (Appendix Table~\ref{tab:app_seeds}).

\FloatBarrier
\subsection{Overall Performance}
\label{sec:taxonomy}
SFG uses fewer tokens than T\&F at comparable pass rates (Table~\ref{tab:overall_performance}). The largest per-model token saving is 76.3\% for GPT-5.6-sol (Appendix Table~\ref{tab:app_tokens}).

\begin{table}[H]
\centering
\small
\begin{tabular*}{\linewidth}{@{\extracolsep{\fill}}llrrr|rrr}
\toprule
& & \multicolumn{3}{c}{KernelBench} & \multicolumn{3}{c}{QiMeng-LibBench}\\
Method & Model & Pass & Token & Speedup & Pass & Token & Speedup\\
\midrule
Vanilla & GPT-5.6-sol & 41/41.0\% & 7.7 & 0.92$\times$ & 10/29.4\% & 5.3 & 0.90$\times$\\
& DeepSeek-V4-Pro & 35/35.0\% & 21.4 & 0.85$\times$ & 8/23.5\% & 20.6 & 0.84$\times$\\
& MiniMax-M3 & 28/28.0\% & 28.1 & 0.83$\times$ & 6/17.6\% & 30.8 & 0.81$\times$\\
& Total & 104/34.7\% & \textbf{19.1} & 0.87$\times$ & 24/23.5\% & \textbf{18.9} & 0.86$\times$\\
\midrule
RAG & GPT-5.6-sol & 45/45.0\% & 15.5 & 0.97$\times$ & 12/35.3\% & 13.9 & 0.95$\times$\\
& DeepSeek-V4-Pro & 42/42.0\% & 37.5 & 0.92$\times$ & 11/32.4\% & 51.6 & 0.90$\times$\\
& MiniMax-M3 & 38/38.0\% & 76.8 & 0.89$\times$ & 9/26.5\% & 79.7 & 0.87$\times$\\
& Total & 125/41.7\% & 43.3 & 0.93$\times$ & 32/31.4\% & 48.4 & 0.91$\times$\\
\midrule
T\&F & GPT-5.6-sol & 62/62.0\% & 48.5 & 1.51$\times$ & 17/50.0\% & 46.5 & 1.55$\times$\\
& DeepSeek-V4-Pro & 56/56.0\% & 65.8 & 1.40$\times$ & 14/41.2\% & 81.4 & 1.44$\times$\\
& MiniMax-M3 & 50/50.0\% & 92.8 & 1.31$\times$ & 11/32.4\% & 94.0 & 1.36$\times$\\
& Total & 168/56.0\% & 69.0 & 1.41$\times$ & 42/41.2\% & 74.0 & 1.46$\times$\\
\midrule
SFG & GPT-5.6-sol & 62/62.0\% & 11.5 & 1.52$\times$ & 17/50.0\% & 11.0 & 1.56$\times$\\
& DeepSeek-V4-Pro & 57/57.0\% & 24.6 & 1.44$\times$ & 15/44.1\% & 30.5 & 1.49$\times$\\
& MiniMax-M3 & 53/53.0\% & 49.7 & 1.37$\times$ & 13/38.2\% & 50.9 & 1.44$\times$\\
& Total & \textbf{172/57.3\%} & 28.6 & \textbf{1.45$\times$} & \textbf{45/44.1\%} & 30.8 & \textbf{1.50$\times$}\\
\bottomrule
\end{tabular*}
\caption{Overall performance, speedup, and token cost on KernelBench (KB) and QiMeng-LibBench (QM). Method lists the generation strategy. Model lists the base LLM. Pass reports passed tasks out of 100 (KB) or 34 (QM) per model, with the percentage. Token is mean thousands of tokens consumed per task. Speedup is the geometric mean wall-clock ratio over passing runs, relative to PyTorch eager execution for KB and the native SIMD implementation in each upstream library for QM. SFG and T\&F use different round and tool-call budgets (Table~\ref{tab:sfg_vs_tf}).}
\label{tab:overall_performance}
\end{table}

\textbf{Method Comparison.} SFG uses 28.6K and 30.8K tokens per task on KB and QM. T\&F uses 69.0K and 74.0K. On the 156 KB runs both methods pass, the SFG minus T\&F speedup difference is $+0.03\times$ with a 95\% confidence interval of $[-0.01,+0.07]\times$ (Appendix Table~\ref{tab:app_performance}). The paired analysis finds no significant speedup difference.

\textbf{Round Cap.} SFG passes more runs with fewer tokens than T\&F at every tested cap (Table~\ref{tab:round_cap}). At the shared two-round cap, T\&F passes 152 KB runs at 45.4K tokens and SFG passes 172 at 28.6K tokens. At five rounds the pass-rate difference is not significant on either benchmark (Appendix Table~\ref{tab:app_planned}).

\begin{table}[!htb]
\centering
\small
\begin{tabular*}{\linewidth}{@{\extracolsep{\fill}}lrrrrrr@{}}
\toprule
& \multicolumn{5}{c}{T\&F round cap $k$} & SFG\\
\cmidrule(lr){2-6}
& 1 & 2 & 3 & 4 & 5 &\\
\midrule
KB pass/300 & 137 & 152 & 160 & 165 & 168 & 172\\
QM pass/102 & 31 & 36 & 39 & 41 & 42 & 45\\
KB token K & 33.6 & 45.4 & 54.9 & 62.3 & 69.0 & 28.6\\
QM token K & 35.5 & 48.1 & 58.4 & 66.4 & 74.0 & 30.8\\
\bottomrule
\end{tabular*}
\caption{Pass counts and mean thousands of tokens per task by T\&F round cap.}
\label{tab:round_cap}
\end{table}

\textbf{Benchmarks and Hardware.} QiMeng-LibBench proves consistently harder than KernelBench, as it involves cross-ISA migration sensitive to vector widths, firmware compatibility, and lane semantics, rather than single-GPU scenarios where facts transfer readily. Accordingly, under SFG, moving to QiMeng-LibBench increases token usage from 28.6K to 30.8K while reducing pass rates from 57.3\% to 44.1\%, reflecting lower fact-transfer efficiency across toolchains.

\textbf{Model Analysis.} On KB, SFG reduces token use relative to T\&F by 76.3\% for GPT-5.6-sol, 62.6\% for DeepSeek-V4-Pro, and 46.4\% for MiniMax-M3. Pass counts match T\&F for GPT-5.6-sol and rise for the other two models.

\FloatBarrier
\subsection{Ablation Study}
\label{sec:ablation}
\textbf{Difficulty and repository.} As shown in Table~\ref{tab:strata}, SFG's gain scales with task complexity. At L1, SFG and T\&F both pass 73 tasks, 17.5 points above Vanilla. At L3, where tasks expand to full model modules and erroneous premises propagate widely, SFG exceeds Vanilla by 36.7 points. Token cost follows the same trend, rising from 22.5K at L1 to 40.0K at L3 for SFG, while T\&F rises from 55.0K to 95.0K. SFG therefore retains T\&F's performance at only 40.9--42.1\% of its tokens across all tiers. QiMeng-LibBench shows the same pattern, with SFG outperforming T\&F on less standardized OpenCV and libjpeg-turbo tasks while matching it on ncnn. This consistent pattern indicates that SFG's main gains arise on high-uncertainty, high-difficulty migration tasks.

\begin{table}[!htb]
\centering
\small
\begin{tabular*}{\linewidth}{@{\extracolsep{\fill}}lrrrrr}
\toprule
Stratum & Runs & Vanilla & RAG & T\&F & SFG\\
\midrule
KB L1 & 120 & 52 & 60 & 73 & 73\\
KB L2 & 120 & 42 & 48 & 64 & 67\\
KB L3 & 60 & 10 & 17 & 31 & 32\\
KB total & 300 & 104 & 125 & 168 & 172\\
QM OpenCV & 24 & 6 & 9 & 13 & 14\\
QM ncnn & 63 & 16 & 19 & 24 & 24\\
QM libjpeg & 15 & 2 & 4 & 5 & 7\\
QM total & 102 & 24 & 32 & 42 & 45\\
\bottomrule
\end{tabular*}
\caption{Pass counts by benchmark stratum, aggregated over three models. Stratum lists the difficulty level (KB L1--L3) or target library (QM). Runs is total evaluation runs per stratum. Vanilla, RAG, T\&F, and SFG columns report the number of passed tasks under each method.}
\label{tab:strata}
\end{table}

\textbf{Hardware Hallucinations.} Among extractable claims with a verdict of Yes or No, Capacity-Hidden and Execution-Hidden contribute 153 refuted claims and 63 of 83 attributable failures (75.9\%). Their miss rates and risk scores are among the highest in Table~\ref{tab:hardware_hallucination}.

\textbf{Validation Levels.} Removing device probing reduces KB passes from 172 to 142 (Table~\ref{tab:component_ablation}). Removing L1 or L2 sends more claims to device probes and increases token and device costs. Static RAG passes 125 KB runs at 43.3K tokens. It adds three passages before generation. Appendix Tables~\ref{tab:app_planned} and \ref{tab:app_ablation} provide paired tests and further ablations.

\begin{table}[H]
\centering
\small
\begin{tabular*}{\linewidth}{@{\extracolsep{\fill}}lrrrr@{}}
\toprule
Variant & KB/300 & QM/102 & KB K & Dev. s\\
\midrule
SFG & 172 & 45 & 28.6 & 5.2\\
\midrule
\multicolumn{5}{@{}l}{Validation}\\
w/o L1 & 166 & 44 & 36.4 & 8.1\\
w/o L2 & 163 & 43 & 34.7 & 7.4\\
w/o L3 & 142 & 42 & 33.9 & 4.3\\
RAG & 125 & 32 & 43.3 & 2.8\\
\midrule
\multicolumn{5}{@{}l}{Timing}\\
Delayed grounding & 161 & 40 & 40.5 & --\\
\midrule
\multicolumn{5}{@{}l}{Property selection}\\
Capacity only & 135 & 38 & 31.1 & 2.5\\
Execution only & 131 & 43 & 32.1 & 2.7\\
11 Interface & 119 & 31 & 37.4 & 6.6\\
16 Visible & 122 & 30 & 39.8 & 7.3\\
23 Hidden & 172 & 46 & 45.2 & 8.1\\
No gate (39) & 173 & 47 & 53.1 & 9.2\\
Random 4 & 137 & 38 & 28.1 & 5.0\\
\bottomrule
\end{tabular*}
\caption{SFG ablations. The KB token and device columns show means per task in thousands of tokens and seconds of device validation.}
\label{tab:component_ablation}
\end{table}

\textbf{Timing.} Delayed grounding uses SFG's extractor, whitelist, validation levels, and two-round cap. It validates after the full initial draft and revises using verified facts alone. Delayed grounding passes 11 fewer KB runs and 5 fewer QM runs than SFG and uses 41.6\% and 51.9\% more tokens, respectively. Intervention timing can change which claims the agent makes.

\textbf{Error Propagation.} We rerun extraction on all 300 KB and 102 QM trajectories. The rerun covers each trajectory from the start to the end of coding and uses the full 39-property library with L1--L3 validation. Within each trajectory, we count a refuted claim only once for each distinct combination of subject, property, relation, and value. The mean number of erroneous claims per task is 4.12 for SFG. It is 13.29 for Delayed grounding and 24.1 for T\&F. Shorter outputs may also lower these counts.

\textbf{Property Selection.} Checking all Hidden properties adds 68 KB passes over Vanilla. Checking Interface or Visible properties adds 15 or 18, respectively. SFG's four Hidden properties match all 23 on KB with 36.7\% fewer tokens. A random four-property list passes 137 KB runs. Checking all 39 properties adds one KB pass and two QM passes over SFG and raises mean KB tokens from 28.6K to 53.1K.

\section{Limitations}

\textbf{Transfer.} We run KernelBench on an A100 GPU held out during calibration. With the RTX 4090 rules, probes, and whitelist frozen, SFG passes 158 runs at 37.1K tokens per task. T\&F passes 161 runs at 73.4K tokens, a token saving of 49.5\% for SFG. Recalibration on A100 discovery tasks raises SFG to 168 passes at 32.2K tokens. This test covers transfer within the same hardware family on KernelBench. A new family needs its own rule library and discovery calibration. Appendix~\ref{app:claim_schema} describes how to add a property.

\textbf{Coverage.} The extractor reaches 97.3\% precision at 44.2\% recall, leaving 55.8\% of hardware claims outside verification coverage (Appendix Table~\ref{tab:app_extraction}). Of 463 extracted Capacity-Hidden and Execution-Hidden claims, 33.9\% end with an undecided verdict (Appendix Table~\ref{tab:app_funnel}). Fixed-width simulation further limits RISC-V checks.

\section{Conclusion}
Our taxonomy classifies hardware claims by property type and expected error exposure. Among extractable claims with a decided verdict, Capacity-Hidden and Execution-Hidden account for 75.9\% of attributable failures and have the two highest miss rates and risk scores in Table~\ref{tab:hardware_hallucination}. SFG selects high-risk claims during generation and injects verified facts after tool calls. In the propagation study, we count 4.12 erroneous claims per task with early grounding, compared with 13.29 for delayed grounding and 24.1 for Test-and-fix. The evaluation on KernelBench and QiMeng-LibBench also shows that SFG uses up to 76.3\% fewer tokens than Test-and-fix at comparable pass rates.

\section*{Acknowledgments}
This work is supported by the Strategic Priority Research Program of the Chinese Academy of Sciences (Grant No. XDA0700201, XDA0700200, XDA0700000).
\label{endbody}
\bibliographystyle{plainnat}
\bibliography{aaai2027}

\clearpage
\appendix
\setcounter{secnumdepth}{1}
\counterwithin{table}{section}
\counterwithin{figure}{section}
\renewcommand{\thetable}{\thesection\arabic{table}}
\renewcommand{\thefigure}{\thesection\arabic{figure}}

\section{Hardware Claim Schema}
\label{app:claim_schema}
The frozen schema binds each property to one taxonomy dimension, relation, expected exposure, and preferred validation level. Capacity contains 13 properties, Execution contains 15, and Interface contains 11. H means ordinary feedback is not expected to locate the conflicting claim. V means compilation, linking, or execution provides a strong rejection signal. L1 reads a static specification, L2 uses a compiler-family probe, and L3 probes the configured target environment. KernelBench and native CPU runs use physical targets. RISC-V uses QEMU with fixed VLEN 256. Timeouts, unavailable tools, and unavailable targets return \texttt{NA}.

\begin{table}[!htb]
\centering
\normalsize
\begin{tabular*}{\linewidth}{@{\extracolsep{\fill}}lllll@{}}
\toprule
Property & Dim. & Relation & Exposure & Preferred check\\
\midrule
\texttt{shared\_mem\_per\_block\_static} & C & \texttt{le} & V & L2 compile\\
\texttt{shared\_mem\_per\_block\_dynamic} & C & \texttt{le} & H & L3 device\\
\texttt{regs\_per\_thread} & C & \texttt{le} & V & L2 compile\\
\texttt{max\_threads\_per\_block} & C & \texttt{le} & V & L1 table\\
\texttt{l2\_cache\_bytes} & C & \texttt{eq} & H & L1 table\\
\texttt{sm\_count} & C & \texttt{eq} & H & L1 table\\
\texttt{vector\_reg\_bits} & C & \texttt{eq} & H & L3 device\\
\texttt{max\_threads\_per\_sm} & C & \texttt{le} & H & L1 table\\
\texttt{regs\_per\_block} & C & \texttt{le} & V & L2 compile\\
\texttt{shared\_mem\_per\_sm} & C & \texttt{le} & H & L1 table\\
\texttt{shared\_mem\_optin\_per\_block} & C & \texttt{le} & H & L3 device\\
\texttt{max\_grid\_dim\_x} & C & \texttt{le} & V & Runtime code\\
\texttt{global\_mem\_bytes} & C & \texttt{eq} & H & L3 device\\
\midrule
\texttt{warp\_size} & E & \texttt{eq} & H & L1 table\\
\texttt{fp\_assoc\_reorder\_safe} & E & \texttt{impl} & H & L3 device\\
\texttt{fp\_rounding\_mode} & E & \texttt{impl} & H & L3 device\\
\texttt{atomic\_memory\_order} & E & \texttt{impl} & H & L3 device\\
\texttt{cross\_lane\_shuffle\_bound} & E & \texttt{impl} & H & L3 device\\
\texttt{memory\_consistency\_model} & E & \texttt{impl} & H & L3 device\\
\texttt{async\_copy\_commit\_semantics} & E & \texttt{impl} & V & Runtime code\\
\texttt{tensor\_core\_shape\_constraint} & E & \texttt{in} & V & L2 compile\\
\texttt{block\_sync\_semantics} & E & \texttt{impl} & H & L3 device\\
\texttt{warp\_sync\_mask\_semantics} & E & \texttt{impl} & H & L3 device\\
\texttt{async\_copy\_wait\_semantics} & E & \texttt{impl} & H & L3 device\\
\texttt{tensor\_core\_accumulator\_precision} & E & \texttt{impl} & H & L3 device\\
\texttt{vector\_lane\_index\_semantics} & E & \texttt{impl} & H & L3 device\\
\texttt{vector\_tail\_policy\_semantics} & E & \texttt{impl} & H & L3 device\\
\texttt{vector\_length\_agnostic\_semantics} & E & \texttt{impl} & H & L3 device\\
\midrule
\texttt{intrinsic\_exists} & I & \texttt{in} & V & L2 compile\\
\texttt{intrinsic\_enabled\_by\_firmware} & I & \texttt{in} & H & L3 device\\
\texttt{arch\_target\_supported} & I & \texttt{ge} & V & L2 compile\\
\texttt{driver\_api\_available} & I & \texttt{in} & V & Runtime code\\
\texttt{isa\_extension\_present} & I & \texttt{in} & H & L3 device\\
\texttt{intrinsic\_header\_available} & I & \texttt{in} & V & L2 compile\\
\texttt{inline\_asm\_mnemonic\_available} & I & \texttt{in} & V & L2 assemble\\
\texttt{compiler\_feature\_macro\_available} & I & \texttt{in} & V & L2 preprocess\\
\texttt{target\_abi\_supported} & I & \texttt{in} & V & L2 link\\
\texttt{runtime\_library\_symbol\_available} & I & \texttt{in} & V & L2 link\\
\texttt{device\_attribute\_query\_available} & I & \texttt{in} & V & Runtime code\\
\bottomrule
\end{tabular*}
\caption{Frozen 39-property Hardware Claim schema.\label{tab:app_schema}}
\end{table}

To add a property, first write an extraction rule that turns a code or build assertion into a claim. For example, the current schema can be extended to cover the maximum resident thread blocks per streaming multiprocessor. Assign this property a Hidden label if ordinary feedback is expected to miss an incorrect limit. Set the validation order and write a probe template, such as a device attribute query for the maximum resident block count. Use discovery runs to estimate its risk $r(p)$ from measured miss rates and replay weights. The calibrated risk threshold determines whether to add it to the whitelist.

\section{Benchmarks and Reproducibility Details}
\label{app:benchmarks}
KernelBench contributes 250 GPU optimization tasks from Levels 1 through 3. QM-LibBench contributes 85 cross-ISA SIMD migration tasks from OpenCV, ncnn, and libjpeg-turbo. Both benchmarks are split at task level, and outputs from all three models for one task stay in the same split.

\begin{table}[!htb]
\centering
\normalsize
\begin{tabular*}{\linewidth}{@{\extracolsep{\fill}}lrrrrr@{}}
\toprule
Stratum & Total & Disc. & Eval. & Disc. runs & Eval. runs\\
\midrule
KB L1 & 100 & 60 & 40 & 180 & 120\\
KB L2 & 100 & 60 & 40 & 180 & 120\\
KB L3 & 50 & 30 & 20 & 90 & 60\\
KB total & 250 & 150 & 100 & 450 & 300\\
QM OpenCV & 21 & 13 & 8 & 39 & 24\\
QM ncnn & 51 & 30 & 21 & 90 & 63\\
QM libjpeg & 13 & 8 & 5 & 24 & 15\\
QM total & 85 & 51 & 34 & 153 & 102\\
\bottomrule
\end{tabular*}
\caption{Stratified task split. Runs equal tasks times three models.\label{tab:app_split}}
\end{table}

\begin{table}[!htb]
\centering
\normalsize
\begin{tabular*}{\linewidth}{@{\extracolsep{\fill}}lllll@{}}
\toprule
Platform & Compiler & Runtime & Build & Target flag\\
\midrule
CUDA RTX 4090 & nvcc 12.8, gcc 11.4 & CUDA 12.8 & CMake 3.27 & \texttt{sm\_89}\\
x86\_64 & gcc 11.4, clang 14 & glibc 2.35 & CMake 3.27 & native\\
ARM64 & gcc 12.2 & glibc 2.36 & CMake 3.25 & cortex-a76\\
LoongArch64 & gcc 13.1 & glibc 2.37 & CMake 3.28 & loongarch64\\
RISC-V64 & gcc 13.2 & QEMU 8.1 & CMake 3.28 & VLEN 256\\
\bottomrule
\end{tabular*}
\caption{Evaluation platforms and toolchains.\label{tab:app_tools}}
\end{table}

Discovery data is used for trajectory collection, rule writing, validation-template checks, property-risk ranking, and SFG calibration. The schema, extraction rules, adjudication order, probes, whitelist, and stop conditions are frozen before evaluation. Reproduction records include task and split identifiers, model settings, prompt hashes, raw responses, token logs, targets, toolchains, claim records, probe source and output, SFG trajectories, replay patches, and evaluation logs. Cache keys contain subject, property, relation, normalized value, source anchor, toolchain, device, probe version, and configuration hash.

\FloatBarrier
\subsection{Agent Configuration and Stop Conditions}
All methods use the same agent scaffold, test harness, timeout, and cache policy. Every model call uses temperature $T=0$, top-$p=0.95$, and an 8K-token output limit. Test-and-fix runs at most five compile-and-test feedback rounds, each returning diagnostics before the agent revises the code. SFG instead runs at most $k=2$ proactive claim-validation and fact-injection rounds, with $k$ calibrated on discovery data and frozen before evaluation. These limits govern different operations and do not form a shared round or tool-call budget. We impose neither a common tool-call cap across methods nor a 100-line revision limit. A failed hardware probe is retried at most three times; a timeout or unavailable tool or target yields \texttt{NA}.

\textbf{Delayed grounding.} We keep SFG's extractor, whitelist, L1--L3 checks, and two-round cap. The initial draft is generated in full before extraction and validation start. The agent then revises the completed draft using verified facts, with rechecks after revision. Generation proceeds uninterrupted, and compiler and test diagnostics are withheld from the agent.

\textbf{Test-and-fix round caps.} We run the same compile-and-test feedback loop on the evaluation splits with caps $k=1$ through $5$. A passing run stops early. The SFG comparison uses the frozen two-round grounding cap.

\textbf{Held-out A100.} We repeat the KernelBench evaluation on the A100 with the RTX 4090 extraction rules, probe templates, and whitelist frozen. Probes query the A100 for device facts, and cached results are keyed by device. A separate run recalibrates SFG on A100 discovery tasks before evaluating it on the held-out tasks.

\section{Detailed Method Results}
\label{app:method_results}
\begin{table}[H]
\centering
\setlength{\tabcolsep}{4pt}
\normalsize
\begin{tabular*}{\linewidth}{@{\extracolsep{\fill}}lrrrrrrrr@{}}
\toprule
Method & KB L1/120 & L2/120 & L3/60 & KB/300 & OpenCV/24 & ncnn/63 & libjpeg/15 & QM/102\\
\midrule
Vanilla & 52 & 42 & 10 & 104 & 6 & 16 & 2 & 24\\
Static RAG & 60 & 48 & 17 & 125 & 9 & 19 & 4 & 32\\
Device query & 62 & 54 & 26 & 142 & 10 & 22 & 4 & 36\\
Test-and-fix & 73 & 64 & 31 & 168 & 13 & 24 & 5 & 42\\
Full grounding & 74 & 67 & 32 & 173 & 15 & 25 & 7 & 47\\
SFG & 73 & 67 & 32 & 172 & 14 & 24 & 7 & 45\\
\bottomrule
\end{tabular*}
\caption{Pass counts by benchmark stratum.\label{tab:app_strata}}
\end{table}

\begin{table}[!htb]
\centering
\normalsize
\begin{tabular*}{\linewidth}{@{\extracolsep{\fill}}lrrrrrr|rrrrrr@{}}
\toprule
& \multicolumn{6}{c}{KernelBench} & \multicolumn{6}{c}{QM-LibBench}\\
Model & Van. & RAG & Tool & T\&F & Full & SFG & Van. & RAG & Tool & T\&F & Full & SFG\\
\midrule
GPT-5.6-sol & 41 & 45 & 50 & 62 & 62 & 62 & 10 & 12 & 14 & 17 & 18 & 17\\
DeepSeek-V4-Pro & 35 & 42 & 48 & 56 & 58 & 57 & 8 & 11 & 12 & 14 & 16 & 15\\
MiniMax-M3 & 28 & 38 & 44 & 50 & 53 & 53 & 6 & 9 & 10 & 11 & 13 & 13\\
\bottomrule
\end{tabular*}
\caption{Pass counts by model. KB denominator is 100 and QM denominator is 34 per cell.\label{tab:app_models}}
\end{table}

\begin{table}[!htb]
\centering
\setlength{\tabcolsep}{2.5pt}
\small
\begin{tabular*}{\linewidth}{@{\extracolsep{\fill}}lrrrrrrr|rrrrrrr@{}}
\toprule
& \multicolumn{7}{c}{KernelBench} & \multicolumn{7}{c}{QM-LibBench}\\
Model & Van. & RAG & Tool & T\&F & Full & SFG & Save & Van. & RAG & Tool & T\&F & Full & SFG & Save\\
\midrule
GPT-5.6-sol & 7.7 & 15.5 & 44.8 & 48.5 & 45.0 & 11.5 & 76.3\% & 5.3 & 13.9 & 38.0 & 46.5 & 40.0 & 11.0 & 76.3\%\\
DeepSeek-V4-Pro & 21.4 & 37.5 & 50.8 & 65.8 & 55.1 & 24.6 & 62.6\% & 20.6 & 51.6 & 60.0 & 81.4 & 60.0 & 30.5 & 62.5\%\\
MiniMax-M3 & 28.1 & 76.8 & 59.8 & 92.8 & 59.1 & 49.7 & 46.4\% & 30.8 & 79.7 & 64.3 & 94.0 & 65.0 & 50.9 & 45.9\%\\
Mean & 19.1 & 43.3 & 51.8 & 69.0 & 53.1 & 28.6 & 58.6\% & 18.9 & 48.4 & 54.1 & 74.0 & 55.0 & 30.8 & 58.4\%\\
\bottomrule
\end{tabular*}
\caption{Mean tokens per task in thousands. Savings compare SFG with Test-and-fix.\label{tab:app_tokens}}
\end{table}

\begin{table}[!htb]
\centering
\normalsize
\begin{tabular*}{\linewidth}{@{\extracolsep{\fill}}lrrrrrrrr@{}}
\toprule
& \multicolumn{2}{c}{Vanilla} & \multicolumn{2}{c}{RAG} & \multicolumn{2}{c}{Test-and-fix} & \multicolumn{2}{c}{SFG}\\
Stratum & Token & Speedup & Token & Speedup & Token & Speedup & Token & Speedup\\
\midrule
KB L1 & 14.5 & 0.90$\times$ & 34.0 & 0.96$\times$ & 55.0 & 1.47$\times$ & 22.5 & 1.50$\times$\\
KB L2 & 19.0 & 0.85$\times$ & 44.0 & 0.92$\times$ & 70.0 & 1.40$\times$ & 29.0 & 1.44$\times$\\
KB L3 & 28.5 & 0.78$\times$ & 60.5 & 0.86$\times$ & 95.0 & 1.32$\times$ & 40.0 & 1.37$\times$\\
KB total & 19.1 & 0.87$\times$ & 43.3 & 0.93$\times$ & 69.0 & 1.41$\times$ & 28.6 & 1.45$\times$\\
QM OpenCV & 19.0 & 0.86$\times$ & 50.0 & 0.91$\times$ & 76.0 & 1.52$\times$ & 31.5 & 1.60$\times$\\
QM ncnn & 17.0 & 0.88$\times$ & 43.5 & 0.94$\times$ & 67.0 & 1.56$\times$ & 28.0 & 1.64$\times$\\
QM libjpeg & 27.0 & 0.70$\times$ & 66.5 & 0.80$\times$ & 100.0 & 0.97$\times$ & 41.5 & 0.99$\times$\\
QM total & 18.9 & 0.86$\times$ & 48.4 & 0.91$\times$ & 74.0 & 1.46$\times$ & 30.8 & 1.50$\times$\\
\bottomrule
\end{tabular*}
\caption{Mean tokens per task and geometric-mean speedup by benchmark stratum. Token counts are in thousands.\label{tab:app_strata_efficiency}}
\end{table}

\section{Statistical Protocol and Instrument Quality}
\label{app:statistics}
Human audits are stratified by benchmark, taxonomy cell, and validation level. Main pass-rate comparisons use a Cochran-Mantel-Haenszel test stratified by model. Difference intervals use 2,000 task-clustered bootstrap samples, single proportions use Wilson intervals, and planned comparisons use Holm correction. Planned comparisons form three families, and Holm correction applies inside each family only. Table~\ref{tab:app_planned} reports every one of them.

\begin{table}[!htb]
\centering
\normalsize
\begin{tabular*}{\linewidth}{@{\extracolsep{\fill}}lrr@{}}
\toprule
Measure & KernelBench & QM-LibBench\\
\midrule
Covered audited failures & 129/196 & 51/78\\
Correct verdicts in audit & 190/200 & 193/200\\
Discovery attribution & 81/304 & 46/119\\
T\&F passes with errors & 44/168 & 11/42\\
Runs with conflicting claims & 43/450 & 18/153\\
\bottomrule
\end{tabular*}
\caption{Instrument quality and replay checks.\label{tab:app_instrument}}
\end{table}

The rule extractor covers 221 of 500 manually identified claims and gives 214 correct verdicts among 220 decidable extracted claims. An LLM extractor covers 270 of 500 and gives 178 correct verdicts among 250 adjudicated claims. Two annotators reach Cohen's $\kappa=0.84$. Validation changes across same-model device instances in 23 of 202 checks.

\begin{table}[!htb]
\centering
\normalsize
\begin{tabular*}{\linewidth}{@{\extracolsep{\fill}}llrrr@{}}
\toprule
Benchmark & Method & Tasks & Passes per seed & SD pp\\
\midrule
KernelBench & Test-and-fix & 40 & 68, 67, 68 / 120 & 0.5\\
KernelBench & SFG & 40 & 69, 68, 70 / 120 & 0.8\\
QM-LibBench & Test-and-fix & 15 & 19, 18, 20 / 45 & 2.2\\
QM-LibBench & SFG & 15 & 21, 20, 22 / 45 & 2.2\\
\bottomrule
\end{tabular*}
\caption{Three-seed subset reruns. Each count uses all three models.\label{tab:app_seeds}}
\end{table}

\begin{table}[!htb]
\centering
\normalsize
\begin{tabular*}{\linewidth}{@{\extracolsep{\fill}}lrrrrrr@{}}
\toprule
Model & KB Ver. & KB Ref. & KB rate & QM Ver. & QM Ref. & QM rate\\
\midrule
GPT-5.6-sol & 222 & 75 & 33.8\% & 94 & 27 & 28.7\%\\
DeepSeek-V4-Pro & 221 & 92 & 41.6\% & 93 & 34 & 36.6\%\\
MiniMax-M3 & 222 & 108 & 48.6\% & 93 & 41 & 44.1\%\\
\bottomrule
\end{tabular*}
\caption{Refuted claims by model on evaluation data.\label{tab:app_error_model}}
\end{table}

\begin{table}[!htb]
\centering
\setlength{\tabcolsep}{4pt}
\scriptsize
\begin{tabular*}{\linewidth}{@{\extracolsep{\fill}}llllrlrrr@{}}
\toprule
Family & Comparison & Bench & Test & Statistic & Effect size & 95\% CI & Raw $p$ & Holm $p$\\
\midrule
A pass rate & SFG $-$ T\&F & KB & CMH $\chi^2_1$ & 0.31 & $+1.3$ pp, OR 1.06 & $[-3.3, +5.9]$ & .580 & .580\\
A pass rate & SFG $-$ T\&F & QM & CMH $\chi^2_1$ & 1.75 & $+2.9$ pp, OR 1.13 & $[-1.4, +7.2]$ & .186 & .372\\
A pass rate & SFG $-$ RAG & KB & CMH $\chi^2_1$ & 35.02 & $+15.7$ pp, OR 1.89 & $[+10.5, +20.9]$ & 3.3e$-$09 & 1.3e$-$08\\
A pass rate & SFG $-$ RAG & QM & CMH $\chi^2_1$ & 20.48 & $+12.7$ pp, OR 1.73 & $[+7.2, +18.2]$ & 6.0e$-$06 & 1.8e$-$05\\
A pass rate & SFG $-$ Vanilla & KB & CMH $\chi^2_1$ & 117.76 & $+22.7$ pp, OR 2.55 & $[+18.6, +26.8]$ & 2.0e$-$27 & 1.2e$-$26\\
A pass rate & SFG $-$ Vanilla & QM & CMH $\chi^2_1$ & 58.03 & $+20.6$ pp, OR 2.59 & $[+15.3, +25.9]$ & 2.6e$-$14 & 1.3e$-$13\\
\midrule
B token & SFG $-$ T\&F & KB & Wilcoxon $z$ & $-14.56$ & med. $-37.5$K, $r_{rb}$ $-0.97$ & $[-40.7, -34.3]$ & 4.9e$-$48 & 9.8e$-$48\\
B token & SFG $-$ T\&F & QM & Wilcoxon $z$ & $-8.68$ & med. $-40.6$K, $r_{rb}$ $-0.99$ & $[-44.5, -36.7]$ & 4.0e$-$18 & 4.0e$-$18\\
\midrule
C ablation & SFG $-$ w/o L1 & KB & McNemar exact & $b/c$ 11/5 & $+2.0$ pp, OR 2.20 & $[-0.6, +4.6]$ & .210 & .210\\
C ablation & SFG $-$ w/o L2 & KB & McNemar exact & $b/c$ 13/4 & $+3.0$ pp, OR 3.25 & $[+0.3, +5.7]$ & .049 & .098\\
C ablation & SFG $-$ w/o L3 & KB & McNemar exact & $b/c$ 36/6 & $+10.0$ pp, OR 6.00 & $[+5.8, +14.2]$ & 2.8e$-$06 & 8.5e$-$06\\
\bottomrule
\end{tabular*}
\caption{Planned comparisons with test statistics, effect sizes, intervals, and Holm-corrected $p$ values. T\&F denotes Test-and-fix.\label{tab:app_planned}}
\end{table}

Each family receives Holm correction on its own, with $m=6$ for family A, $m=2$ for family B, and $m=3$ for family C. No correction crosses families. Family A compares pass rates across methods with a Cochran-Mantel-Haenszel $\chi^2$ stratified by model, reports risk difference in percentage points together with the Mantel-Haenszel common odds ratio, and takes intervals from 2,000 task-clustered bootstrap resamples. Family B compares per-task tokens with a task-paired Wilcoxon signed-rank test, reports the paired median difference and the rank-biserial correlation $r_{rb}$, and takes intervals from the Hodges-Lehmann paired median estimate. Family C compares the three level-wise ablations of Table~\ref{tab:component_ablation}, where the same 300 runs repeat under every variant, so it uses an exact McNemar test instead. The statistic column gives the two discordant-pair counts $b$ and $c$, with $b$ counting runs that SFG passes and the variant fails, the effect size gives the risk difference and the discordant-pair odds ratio $b/c$, and the interval uses the Newcombe paired method.

Three conclusions follow. The SFG-to-Test-and-fix pass-rate difference misses significance on both benchmarks and both intervals cover zero, so the paper claims only comparable pass rates. The advantage over RAG and Vanilla and the token saving over Test-and-fix all stay significant after correction, and a rank-biserial correlation near $-1$ indicates that SFG uses fewer tokens on nearly every task. Among the three validation levels, only L3 remains significant after correction, L2 sits at the boundary, and L1 shows its value in cost rather than pass rate, matching the simultaneous rise in tokens and device seconds once L1 is removed.

\section{SFG Calibration}
\label{app:calibration}
SFG calibration uses discovery data only. The frozen setting uses threshold $\tau=0.10$, maximum rounds $k=2$, and four properties. Utility is $U(\tau)=\mathrm{pass}(\tau)-0.25\,\mathrm{token}(\tau)$, with pass in percentage points and token in thousands per task.

\begin{table}[!htb]
\centering
\normalsize
\begin{tabular*}{\linewidth}{@{\extracolsep{\fill}}rrrrrr@{}}
\toprule
$\tau$ & Properties & Pass & Token K & Selected claims & Utility\\
\midrule
0.00 & 39 & 52.6\% & 53.1 & 2061/2061 & 39.33\\
0.05 & 8 & 51.3\% & 42.2 & 947/2061 & 40.75\\
0.10 & 4 & 50.0\% & 28.8 & 522/2061 & 42.80\\
0.20 & 3 & 48.2\% & 26.0 & 362/2061 & 41.70\\
0.30 & 1 & 46.7\% & 23.4 & 183/2061 & 40.85\\
\bottomrule
\end{tabular*}
\caption{Discovery-split whitelist threshold scan.\label{tab:app_threshold}}
\end{table}

\begin{table}[!htb]
\centering
\normalsize
\begin{tabular*}{\linewidth}{@{\extracolsep{\fill}}rrr@{}}
\toprule
$k$ & Pass rate & Marginal gain\\
\midrule
1 & 45.3\% & NA\\
2 & 50.0\% & 4.7 pp\\
3 & 51.4\% & 1.4 pp\\
4 & 51.7\% & 0.3 pp\\
\bottomrule
\end{tabular*}
\caption{Discovery-split maximum-round scan.\label{tab:app_rounds}}
\end{table}

\section{Extended Hallucination Analysis}
\label{app:hallucination}
\begin{table}[!htb]
\centering
\normalsize
\begin{tabular*}{\linewidth}{@{\extracolsep{\fill}}lrrrrr|rrrrr@{}}
\toprule
& \multicolumn{5}{c}{KernelBench} & \multicolumn{5}{c}{QM-LibBench}\\
Cell & Exec. & NA & Ver. & Err. & Miss & Exec. & NA & Ver. & Err. & Miss\\
\midrule
C-H & 173 & 47 & 126 & 60 & 51 & 76 & 15 & 61 & 18 & 15\\
C-V & 191 & 50 & 141 & 28 & 3 & 81 & 14 & 67 & 22 & 5\\
E-H & 144 & 68 & 76 & 57 & 52 & 70 & 27 & 43 & 18 & 16\\
E-V & 136 & 53 & 83 & 50 & 10 & 60 & 20 & 40 & 11 & 2\\
I-H & 198 & 53 & 145 & 31 & 22 & 41 & 22 & 19 & 16 & 12\\
I-V & 142 & 48 & 94 & 49 & 4 & 74 & 24 & 50 & 17 & 1\\
\midrule
Total & 984 & 319 & 665 & 275 & 142 & 402 & 122 & 280 & 102 & 51\\
\bottomrule
\end{tabular*}
\caption{Evaluation validation funnel.\label{tab:app_funnel}}
\end{table}

Across both benchmarks, 1,386 executable claims split into 945 verifiable and 441 unverifiable claims. Among verifiable claims, 377 are refuted and 193 cross compilation and basic tests.

\begin{table}[H]
\centering
\normalsize
\begin{tabular*}{\linewidth}{@{\extracolsep{\fill}}lrrrr|rrrr@{}}
\toprule
& \multicolumn{4}{c}{KernelBench} & \multicolumn{4}{c}{QM-LibBench}\\
Cell & Miss & Correction & Damage & L1+L2 & Miss & Correction & Damage & L1+L2\\
\midrule
C-H & 51/60 & 18/45 & .340 & 4.8\% & 15/18 & 12/18 & .556 & 4.9\%\\
C-V & 3/28 & 5/28 & .019 & 89.4\% & 5/22 & 4/22 & .041 & 88.1\%\\
E-H & 52/57 & 19/49 & .353 & 6.6\% & 16/18 & 13/18 & .642 & 7.0\%\\
E-V & 10/50 & 9/48 & .038 & 36.1\% & 2/11 & 2/11 & .033 & 35.0\%\\
I-H & 22/31 & 2/27 & .053 & 13.8\% & 12/16 & 1/16 & .047 & 15.8\%\\
I-V & 4/49 & 7/49 & .012 & 69.1\% & 1/17 & 4/17 & .014 & 70.0\%\\
\bottomrule
\end{tabular*}
\caption{Damage components and offline coverage.\label{tab:app_damage}}
\end{table}

\begin{table}[!htb]
\centering
\normalsize
\begin{tabular*}{\linewidth}{@{\extracolsep{\fill}}llrrrr@{}}
\toprule
Benchmark & Split & Executable & Refuted/verifiable & Spearman & Exact $p$\\
\midrule
KernelBench & Discovery & 1454 & 431/999 & .943 & .008\\
KernelBench & Evaluation & 984 & 275/665 & .943 & .008\\
QM-LibBench & Discovery & 607 & 151/360 & .886 & .017\\
QM-LibBench & Evaluation & 402 & 102/280 & .886 & .017\\
\bottomrule
\end{tabular*}
\caption{Split stability.\label{tab:app_stability}}
\end{table}

\begin{table}[!htb]
\centering
\normalsize
\begin{tabular*}{\linewidth}{@{\extracolsep{\fill}}lrrrrr@{}}
\toprule
Property & Risk $r(p)$ & Frequency & Probe cost & Pass gain & Utility\\
\midrule
\texttt{shared\_mem\_per\_block\_dynamic} & .3030 & 8.9\% & 1579 & 3.86 pp & 2.45\\
\texttt{vector\_reg\_bits} & .2586 & 4.6\% & 1290 & 1.35 pp & 1.05\\
\texttt{fp\_assoc\_reorder\_safe} & .2049 & 4.1\% & 1736 & 3.12 pp & 1.80\\
\texttt{atomic\_memory\_order} & .1017 & 7.7\% & 2399 & 0.57 pp & 0.24\\
\texttt{warp\_size} & .0860 & 1.8\% & 2278 & 0.41 pp & 0.18\\
\texttt{max\_threads\_per\_block} & .0792 & 5.8\% & 2189 & 0.31 pp & 0.14\\
\texttt{intrinsic\_enabled\_by\_firmware} & .0670 & 8.2\% & 2310 & 0.25 pp & 0.11\\
\texttt{isa\_extension\_present} & .0510 & 4.8\% & 2075 & 0.18 pp & 0.09\\
\bottomrule
\end{tabular*}
\caption{Discovery property risk and selection evidence.\label{tab:app_property_risk}}
\end{table}

\section{Paired Performance Comparison}
\label{app:performance}
Performance is measured only after full correctness. Each candidate receives three warm-up runs and ten alternating measured runs. Table~\ref{tab:overall_performance} computes geometric-mean speedup over each method's own correctness-qualified runs, so its denominators can differ. Table~\ref{tab:app_performance} instead retains only runs passed by both SFG and Test-and-fix, giving the two methods the same denominator.

\begin{table}[!htb]
\centering
\normalsize
\begin{tabular*}{\linewidth}{@{\extracolsep{\fill}}llrrrrr@{}}
\toprule
Benchmark & Model & Paired runs & T\&F & SFG & Difference & 95\% CI\\
\midrule
KB & GPT-5.6-sol & 57 & 1.52$\times$ & 1.52$\times$ & $+0.00$ & $[-0.06,+0.06]$\\
KB & DeepSeek-V4-Pro & 52 & 1.40$\times$ & 1.44$\times$ & $+0.04$ & $[-0.03,+0.11]$\\
KB & MiniMax-M3 & 47 & 1.31$\times$ & 1.36$\times$ & $+0.05$ & $[-0.04,+0.14]$\\
KB total & Three models & 156 & 1.41$\times$ & 1.44$\times$ & $+0.03$ & $[-0.01,+0.07]$\\
QM total & Three models & 37 & 1.45$\times$ & 1.53$\times$ & $+0.08$ & $[-0.03,+0.19]$\\
\bottomrule
\end{tabular*}
\caption{Paired speedup comparison on runs passed by both methods. KB uses PyTorch eager execution as the reference, and QM uses the native SIMD implementation in each upstream library.\label{tab:app_performance}}
\end{table}

Confidence intervals use 2,000 task-clustered bootstrap resamples, with all three model outputs for one task sampled together. Each paired speedup interval covers zero. The paired and main-table estimates are close on KB. On QM, SFG's additional correct runs include two libjpeg-turbo tasks whose speedups are below $1.0\times$; these runs lower SFG's main-table mean but are absent from the paired subset, explaining the shift from 1.50$\times$ to 1.53$\times$.

\section{Ablations}
\label{app:ablations}
All ablations use the frozen evaluation split, initial outputs, task order, model settings, and harness. Each row changes only the named component.

\begin{table}[!htb]
\centering
\normalsize
\begin{tabular*}{\linewidth}{@{\extracolsep{\fill}}lrrr@{}}
\toprule
Claim group & Precision & Recall & F1\\
\midrule
All claims & 97.3\% & 44.2\% & 60.8\%\\
C-H & 96.2\% & 35.3\% & 51.6\%\\
E-H & 95.8\% & 37.2\% & 53.6\%\\
I-H & 97.7\% & 35.9\% & 52.5\%\\
C-V & 95.0\% & 39.7\% & 56.0\%\\
E-V & 98.9\% & 54.4\% & 70.2\%\\
I-V & 97.5\% & 52.2\% & 68.0\%\\
\bottomrule
\end{tabular*}
\caption{Hardware Claim extraction quality against 500 manually identified claims.\label{tab:app_extraction}}
\end{table}

\begin{table}[!htb]
\centering
\normalsize
\begin{tabular*}{\linewidth}{@{\extracolsep{\fill}}lrrrrrrr@{}}
\toprule
Variant & KB/300 & KB change & QM/102 & QM change & Token K & KB s & QM s\\
\midrule
Full SFG & 172 & 0 & 45 & 0 & 28.6 & 5.2 & 13.5\\
No gate & 173 & 1 & 47 & 2 & 53.1 & 9.2 & 29.6\\
Capacity only & 135 & -37 & 38 & -7 & 31.1 & 2.5 & 6.4\\
Execution only & 131 & -41 & 43 & -2 & 32.1 & 2.7 & 7.1\\
11 Interface & 119 & -53 & 31 & -14 & 37.4 & 6.6 & 18.3\\
16 Visible & 122 & -50 & 30 & -15 & 39.8 & 7.3 & 20.7\\
23 Hidden & 172 & 0 & 46 & 1 & 45.2 & 8.1 & 24.6\\
Delayed grounding & 161 & -11 & 40 & -5 & 40.5 & NA & NA\\
w/o L1 & 166 & -6 & 44 & -1 & 36.4 & 8.1 & 19.5\\
w/o L2 & 163 & -9 & 43 & -2 & 34.7 & 7.4 & 18.6\\
w/o L3 & 142 & -30 & 42 & -3 & 33.9 & 4.3 & 8.3\\
L1 only & 139 & -33 & 39 & -6 & 32.0 & 3.9 & 7.3\\
Static RAG in place of L3 & 128 & -44 & 35 & -10 & 38.0 & 3.0 & 5.9\\
No post-injection recheck & 143 & -29 & 43 & -2 & 34.5 & 5.2 & 13.5\\
Random whitelist & 137 & -35 & 38 & -7 & 28.1 & 5.0 & 12.8\\
Lowest-risk whitelist & 115 & -57 & 29 & -16 & 35.3 & 5.7 & 14.1\\
Oracle whitelist & 174 & 2 & 48 & 3 & 30.5 & 5.9 & 14.6\\
Ground-truth grounding & 183 & 11 & 54 & 9 & NA & NA & NA\\
\bottomrule
\end{tabular*}
\caption{Extended SFG ablations. Change columns are relative to Full SFG. Token K gives mean thousands of tokens per KB task. Delayed grounding uses 46.8K tokens per QM task.\label{tab:app_ablation}}
\end{table}

The three w/o rows share their source runs with Table~\ref{tab:component_ablation}. Each of them removes one validation level and leaves the remaining levels in their frozen order, so the level chain on KernelBench stays monotone. L1 only passes 139 runs, w/o L3 passes 142, w/o L2 passes 163, w/o L1 passes 166, and full SFG passes 172. Removing L1 or L2 pushes claims that a cheap check would have settled onto device probes, so both rows spend more tokens and more device seconds than full SFG. Removing L3 costs 30 runs on KernelBench and only 3 on QM-LibBench, because RISC-V validation runs under a fixed-VLEN simulator where static tables and compile probes already settle part of the device facts. Static RAG in place of L3 passes 11 fewer runs than L1 only. This variant supplies retrieved passages as facts, so a passage for a different device can steer generation toward a wrong value.

Turning the gate off sends all 39 properties into validation and buys 1 extra run on KernelBench and 2 on QM-LibBench for 24.5K and 24.2K extra tokens, so risk filtering keeps nearly all of the correctness at about half the cost. Validating capacity alone or execution alone loses runs in both cases, which indicates that the two dimensions contribute independently. The post-injection recheck catches runs where the agent ignores an injected fact or reintroduces an error of the same kind. The two whitelist controls differ in how properties are chosen. The random whitelist draws four properties uniformly from the 39 and reports the mean over ten fixed draws, while the lowest-risk whitelist takes the last four properties in the risk ranking as a negative control. Ground-truth grounding replaces every refuted claim with the device value without running any probe, giving a pass-rate ceiling.

\end{document}